\documentclass[eqsecnum, prd, superscriptaddress]{revtex4-2}
\usepackage{amsmath,amssymb}
\usepackage{amsthm}
\usepackage{mathtools}
\usepackage{appendix}
\usepackage{comment}
\usepackage{graphicx}
\usepackage{grffile}
\usepackage{mathrsfs}
\usepackage{bm}
\usepackage{url}
\usepackage[colorlinks=true
,urlcolor=DARKBLUE
,anchorcolor=DARKBLUE
,citecolor=DARKBLUE
,filecolor=DARKBLUE
,linkcolor=DARKBLUE
,menucolor=DARKBLUE
,linktocpage=true
,pdfproducer=medialab
,pdfa=true
]{hyperref}
\usepackage{xcolor}
\usepackage{soul}
\usepackage{algorithm}
\usepackage{algorithmic}
\usepackage{natbib}
\usepackage{physics}
\usepackage{siunitx}
\usepackage{acronym}
\usepackage{xspace}

\definecolor{MONZA}{HTML}{CF000F}
\definecolor{DARKBLUE}{HTML}{00008b}
\definecolor{DARKMAGENTA}{HTML}{8b008b}
\definecolor{DARKCYAN}{HTML}{00cfc0}
\begin{document}
\title{Logarithmic non-Gaussianity in 
non-attractor constant-roll inflation}

\author{Yaobin Yang}
\email{yaobin.yang@resceu.s.u-tokyo.ac.jp}
\affiliation{Research Center for the Early Universe (RESCEU),
Graduate School of Science, The University of Tokyo,
Bunkyo-ku, Tokyo 113-0033, Japan}
\affiliation{School of Physics, Science and Engineering, Tongji University, Shanghai 200092, China}

\author{Ying-li Zhang}
\email{yingli@tongji.edu.cn}
\affiliation{School of Physics, Science and Engineering, Tongji University, Shanghai 200092, China}
\affiliation{Asia Pacific Center for Theoretical Physics, Pohang 37673, Korea}
\affiliation{Kavli Institute for the Physics and Mathematics of the Universe (WPI),
The University of Tokyo Institutes for Advanced Study,
The University of Tokyo, Chiba 277-8583, Japan}
\affiliation{Center for Gravitation and Cosmology, Yangzhou University, Yangzhou 225009, China}

\author{Shuichiro Yokoyama}
\email{shu@kmi.nagoya-u.ac.jp}
\affiliation{Kobayashi Maskawa Institute, Nagoya University, 
Chikusa, Aichi 464-8602, Japan}
\affiliation{Department of Physics, Nagoya University, Nagoya, Aichi 464-8602, Japan}
\affiliation{Kavli Institute for the Physics and Mathematics of the Universe (WPI),
The University of Tokyo Institutes for Advanced Study,
The University of Tokyo, Chiba 277-8583, Japan}

\date{\today}
\begin{abstract}
We investigate primordial non-Gaussianity in non-attractor constant-roll inflation
in the presence of non-canonical kinetic terms of the inflaton field.
We demonstrate that the continuous super-horizon evolution in this regime leads to an analytical logarithmic mapping for the curvature perturbation through the $\delta N$ formalism. Crucially, this nonlinear mapping reshapes the probability distribution function (PDF) of the curvature perturbation, $\mathcal{R}$, to produce a heavy exponential tail $P(\mathcal{R})\propto \exp(-\beta\mathcal{R})$ with the positive constant parameter $\beta$, enhancing the probability of large-amplitude curvature perturbations relevant for primordial black hole formation. We find that the resulting local-type non-Gaussianity violates the standard Maldacena's consistency relation.
\end{abstract}
\maketitle

%%%%%%%%%%%
\section{Introduction}
\label{sec:intro}
%%%%%%%%%%%

Primordial curvature perturbations generated during cosmic inflation provide the fundamental seeds for large-scale structure. Various observations have revealed the properties of the primordial fluctuations on cosmological scales, and it is now recognized that they are nearly scale-invariant and Gaussian (see, e.g., Refs.~\cite{Planck:2018vyg, Planck:2019kim, Chaussidon:2024qni}). 
On the other hand, many aspects of small-scale behavior of primordial fluctuations remain unclear, and in recent years, there have been many studies linking the amplification of small-scale fluctuations to the formation of primordial black holes (PBHs) (see, e.g., a review paper~\cite{Escriva:2022duf} and references therein).
Standard single slow-roll inflation predicts nearly scale-invariant and Gaussian fluctuations even on smaller scales, and it is difficult to realize the efficient production of PBHs.
Producing PBHs requires a sufficiently large enhancement of the curvature perturbation on small scales, and 
models in which a plateau appears in the inflaton's potential have been widely discussed as examples of models that give rise to such enhancement~\cite{Ivanov:1994pa, Garcia-Bellido:2017mdw}.
In models that feature such a plateau phase, it is considered important that the inflaton dynamics temporarily depart from the standard slow-roll attractor behavior, and then the evolution of fluctuations in that phase, so-called non-attractor ultra-slow-roll (USR) dynamics, has been widely discussed~(see, e.g., \cite{Motohashi:2017kbs, Biagetti:2018pjj}).
Recently, the constant-roll (CR) model has been discussed as an extension of the USR phase~\cite{Motohashi:2014ppa}. This model also results in the enhancement of the amplitude and is being discussed in the context of PBH production~\cite{Byrnes:2018txb, Motohashi:2019rhu, Motohashi:2023syh}.

One characteristic property of the enhanced primordial curvature perturbations during the USR phase is the deviation from a Gaussian distribution, that is, the non-Gaussianity~\cite{Namjoo:2012aa, Cai:2018dkf}. In particular, recent studies show that the probability distribution function (PDF) of the curvature perturbations exhibits an exponential tail due to the nonlinear mapping between the inflaton's fluctuations and curvature perturbations, and estimating the abundance of PBHs generated from such exponential-tailed primordial curvature perturbations has been extensively discussed~\cite{Cai:2018dkf, Atal:2019cdz, Atal:2019erb, Biagetti:2021eep, Abe:2022xur}. Thus, similarly, it should be interesting to see how the PDF of curvature fluctuations behaves in the case of CR as an extension of USR.
Recently, in light of the logarithmic duality based on the $\delta N$ formalism discussed in Ref.~\cite{Pi:2022ysn}, Ref.~\cite{Inui:2024sce} discussed the PDF of curvature fluctuations in the potential-driven CR model. It showed that, depending on the constant parameter $\beta$ in the CR model, the PDF may have an exponential tail or a Gumbel-distribution-like tail. In particular, it has been confirmed that Maldacena's consistency relation, which gives the specific relation between the spectral tilt and the non-Gaussianity of the primordial curvature perturbations~\cite{Maldacena:2002vr}, holds in the attractor CR case.

In this paper, in light of the logarithmic duality, we systematically investigate primordial non-Gaussianity in non-attractor CR inflation in the presence of non-canonical kinetic terms of the inflaton field within the Horndeski gravity framework. By incorporating a general power-law kinetic function, 
we establish a non-attractor background analogous to USR G-inflation introduced in Ref.~\cite{Hirano:2016gmv}. We demonstrate that this model can also reshape the PDF to produce an exponential tail, inherently enhancing the production of large-amplitude fluctuations relevant for PBH formation. Furthermore, we show that this dynamically active field explicitly violates Maldacena’s consistency relation due to the non-attractor behavior.

This paper is organized as follows. In Section II, we review the non-attractor CR inflation model within the framework of Horndeski gravity, detailing the background evolution, the CR condition, and the stability criteria for scalar perturbations. In Section III, we utilize the $\delta N$ formalism to systematically investigate primordial non-Gaussianity in this setup. We derive the analytical logarithmic mapping for the curvature perturbation, analyze the resulting probability density function characterized by a heavy exponential tail, and demonstrate the explicit violation of Maldacena's consistency relation. Finally, Section IV is devoted to our discussions and conclusions.

%%%%%%%%%%%
\section{non-attractor constant-roll inflation}
%%%%%%%%%%%

In this section, following Ref.~\cite{Hirano:2016gmv}, we briefly review how the constant-roll model is realized by introducing higher-order kinetic terms in the Lagrangian, as well as the fact that it yields a non-attractor solution. We also discuss the stability of perturbations, as discussed in Ref.~\cite{Hirano:2016gmv}.

\subsection{Basic equations}

Let us consider the Horndeski action truncated up to the cubic Galileon term:
\begin{equation}
    S = \int \dd ^4x \sqrt{-g} \left[ \frac{M_{\text{Pl}}^2}{2} R + K(\phi, X) - G(\phi, X) \Box \phi \right]\,,
\label{eq:Lagrangian}
\end{equation}
where $X \equiv -(1/2) g^{\mu\nu} \partial_\mu \phi \partial_\nu \phi$ is the kinetic term. For definiteness, we focus on a class of models where the potential $V(\phi)$ and the kinetic function $K(X)$ can be separated, and the Galileon coupling depends only on the kinetic term, i.e.,
\begin{equation}
    K(\phi, X) = K(X) - V(\phi)\,, \quad G(\phi, X) = G(X)\,.
\end{equation}

In a spatially flat Friedmann-Lema\^{i}tre-Robertson-Walker background $\dd s^2 = -\dd t^2 + a^2(t)\delta_{ij}\dd x^i\dd x^j$ with $X = \dot{\phi}^2/2$ (assuming $\dot{\phi} > 0$), the background dynamics are greatly simplified. Varying this action with respect to the metric and the scalar field $\phi$ directly yields the three governing equations for the background evolution:
\begin{align}
    3 M_{\text{Pl}}^2 H^2 &= V - K + 2 X F \,,\label{Fried1} \\
    M_{\text{Pl}}^2 \dot{H} &= - X F + X G_X \ddot{\phi} \,, \label{Fried2} \\
    \frac{\dd}{\dd t} (\dot{\phi} F) &+ 3 H \dot{\phi} F + \frac{\dd V}{\dd\phi} = 0\,, \label{eq:eom_phi}
\end{align}
where
\begin{equation}\label{Fdef}
    F \equiv K_X + 3 H G_X \dot{\phi}\,,
\end{equation}
and the subscript $X$ denotes a derivative with respect to $X$.
These three equations provide the complete set of background equations for ultra-slow-roll G-inflation~\cite{Hirano:2016gmv}. In the standard canonical limit ($K(X)=X$ and $G(X)=0$), we have $F=1$, and these equations reduce to the standard background equations of the universe dominated by the single canonical scalar field.

%%%%%%%%%%%%%%%%%%%%%
\subsection{Constant-roll (CR) condition}
%%%%%%%%%%%%%%%%%%%%%%
 
To find analytical solutions, we introduce the CR condition, which is a generalization of slow-roll ($\beta \approx 0$) and USR ($\beta \approx 3$)~(see, e.g., \cite{Motohashi:2014ppa, Motohashi:2017aob, Motohashi:2019tyj})
\begin{equation}
    \ddot{\phi} + \beta H\dot{\phi} = 0\,,\label{eq:CR_con}
\end{equation}
where $\beta$ is a constant. This condition indicates that $\dot{\phi} \propto a^{-\beta}$.
Substituting the CR condition into the scalar field equation of motion \eqref{eq:eom_phi}, for non-vanishing $F$, we obtain
\begin{align}
     \dot{\phi}\left[ \frac{\dot{F}}{F} - (\beta-3)H \right] + \frac{1}{F}\frac{\dd V}{\dd\phi} = 0\,. \label{phibackCR}
\end{align}

For our interest, we consider an approximately flat potential where $dV/d\phi \simeq 0$, the equation above is then approximated as
\begin{equation}\label{Fscale}
    \frac{\dot{F}}{F} - (\beta-3) H = 0 \quad \Rightarrow \quad F \propto a^{\beta-3}\,.
\end{equation}

To link this background behavior with the Lagrangian of the inflaton field~\eqref{eq:Lagrangian}, we simply employ a power-law ansatz for $F$ with respect to the kinetic term: $F \propto X^{p-1}$, where $p~(\geq1)$ is a model parameter. Combined with $X = \dot{\phi}^2/2$, this implies $F \propto \dot{\phi}^{2p-2}$. Substituting this back into the equation of motion \eqref{eq:eom_phi}, we can determine the relationship between parameter $\beta$ and $p$
\begin{equation}\label{phibackUSR}
    \frac{\dd}{\dd t}(\dot{\phi}^{2p-1}) + 3H\dot{\phi}^{2p-1} = 0 \quad \Rightarrow \quad \ddot{\phi} + \frac{3}{2p-1}H\dot{\phi} = 0\,.
\end{equation}

Comparing this with CR condition~\eqref{eq:CR_con}, we obtain
\begin{equation}\label{bprelation}
    \beta = \frac{3}{2p-1}\,.
\end{equation}

Using the background equations \eqref{Fried1} and \eqref{Fried2}, together with the CR condition \eqref{eq:CR_con}, the first slow-roll parameter can be written as
\begin{equation}
    \epsilon~\equiv -\frac{\dot{H}}{H^2} = \frac{X F - X G_X \ddot{\phi}}{M_{\text{Pl}}^2 H^2} =  \frac{X (F + \beta H \dot{\phi} G_X)}{M_{\text{Pl}}^2 H^2}\,.
\end{equation}

Under the SR approximation,
the Hubble parameter is nearly constant, so the time dependence of $\epsilon$ is dominated by the numerator. Since both $F$ and the coupling term $H G_X \dot{\phi}$ scale proportionally to $X^{p-1}$, the first slow-roll parameter scales with the scale factor as
\begin{equation}
    \epsilon \propto X^p \propto \dot{\phi}^{2p} \propto a^{-2p\beta} \,.
\end{equation}

The second slow-roll parameter can be expressed as
\begin{equation}\label{etadef}
    \eta  \equiv \frac{\dot{\epsilon}}{H\epsilon}= -2p\beta = -(\beta + 3) =-\frac{6p}{2p-1}\,,
\end{equation}
where we have used the relation \eqref{bprelation}. For the canonical scalar field limit ($p = 1$), we recover $\beta = 3$ and $\eta = -6$, which is the standard result for conventional USR inflation. In this generalized non-attractor regime, because $\epsilon$ decays exponentially with e-folds while $\eta$ remains a large negative constant, the cosmological background exhibits strong non-attractor behavior.

%%%%%%%%%%%%%%%%
\subsection{Stability of scalar perturbations} 
%%%%%%%%%%%%%%%%

Following the analysis of USR G-inflation in Ref.~\cite{Hirano:2016gmv}, the quadratic action for the curvature perturbation on uniform $\phi$ can be written as
\begin{equation}
    S_{\mathcal{R}}^{(2)}=\int \mathrm{d}t\mathrm{d}^3xa^3\left[G_S\dot{\mathcal{R}}^{2}-\frac{F_S}{a^2}(\partial_i\mathcal{R})^2\right]\,.
\end{equation}

The absence of ghost and gradient instabilities requires
\begin{equation}\label{ghostcondition}
    G_S>0\,,\qquad F_S>0\,,
\end{equation}
respectively. The explicit forms of $F_S$ and $G_S$ depend on which term dominates $F$ in Eq.~\eqref{Fdef}. We are especially interested in two cases presented in Ref.~\cite{Hirano:2016gmv}: when the $K_X$ term dominates over the Galileon term in Eq.~\eqref{Fdef} ($|K_X| \gg |3HG_X\dot{\phi}|$), the coefficients reduce to

\begin{equation}\label{Kdomi}
    F_S=M_{\rm Pl}^2\epsilon\,,
\qquad G_S= \frac{M_{\rm Pl}^2\epsilon}{-1-\eta/3}\,,
\end{equation}
whereas when the Galileon term $3HG_X\dot{\phi}$ dominates  ($|3HG_X\dot{\phi}| \gg |K_X|$), one obtains
\begin{equation}\label{Gdomi}
    F_S=\frac{M_{\rm Pl}^2\epsilon}{-\eta}\,,
\qquad
G_S=
\frac{9M_{\rm Pl}^2\epsilon}{\eta(3+\eta)}\,.
\end{equation}

In our model, as explained below \eqref{Fscale}, we are interested in the regime where $p\geq1$. Combining this condition with~\eqref{etadef}, we obtain $-3>\eta\geq-6$. Inserting this relation into ~\eqref{Kdomi} and \eqref{Gdomi}, provided that $\epsilon>0$, in either the $K_X$- or $G_X$-dominated case, the scalar perturbations are free of ghost and gradient instabilities at linear order. Hence, in the following, we work in the parameter regime where $p\geq1$ and $\epsilon>0$. Using \eqref{bprelation}, this further constrains the parameter $\beta$ such that

\begin{equation}
    0<\beta\leq3\,.
\end{equation}

As we will demonstrate below, this constraint will lead to the upper bound on the local non-Gaussianity in our non-attractor constant-roll inflation model.

%%%%%%%%%%%%%%%%%
\section{Primordial non-Gaussianity in light of $\delta N$ formalism}
%%%%%%%%%%%%%%%%%

Let us investigate the non-linear mapping between the curvature perturbations and the fluctuations of the scalar field by making use of the $\delta N$ formalism~\cite{Starobinsky:1985ibc, Sasaki:1995aw, Sasaki:1998ug}.

%%%%%%%%%%%%%%%%%%%%%%%
\subsection{General solution of the scalar field in the non-attractor CR phase}
%%%%%%%%%%%%%%%%%%%%%%%

First, we derive the expression for the $e$-folding number as a function of the scalar field in the non-attractor CR phase.
In the non-attractor CR phase introduced in the previous section, the background equation of motion of the scalar field ~\eqref{phibackUSR} can be rewritten as
\begin{equation}\label{phibackUSRN}
\frac{\dd^2\phi}{\dd N^2} - \frac{3}{2p-1}\frac{\dd \phi}{\dd N} = 0 \,,\qquad \dd N \equiv -H \dd t \,.
\end{equation}

The general solution of ~\eqref{phibackUSRN} can be obtained as~\cite{Pi:2022ysn}
\begin{align}
\phi(N) &= C_+ e^{\frac{3}{2p-1}(N-N_*)} + C_- \,,\label{phiNsol} \\
\pi(N) &= -\frac{3C_+}{2p-1}  e^{\frac{3}{2p-1}(N-N_*)} \,,\label{piNsol} 
\end{align}
where $\pi\equiv -\dd\phi/\dd N $ denotes the field velocity. The integration constants $C_+$ and $C_-$ are fixed by the field value $\phi_*$ and velocity $\pi_*$ at the reference time $N_*$:
\begin{equation}\label{Csol}
\begin{cases}
C_+ = -\dfrac{2p-1}{3}\pi_* \,, \\
C_- = \phi_* + \dfrac{2p-1}{3}\pi_* \,.
\end{cases}
\end{equation}

It then follows that the $e$-folding number difference and the field velocity are related by
\begin{equation}
N-N_* = \frac{2p-1}{3}\ln \left(\frac{\pi}{\pi_*}\right)\,.
\end{equation}

The exponential dependence of $\pi$ on $N$ indicates that the background does not approach a standard attractor solution during this phase. 
Specifically, while the background field velocity decays as $\pi \propto a^{-\beta}$ in physical time, trajectories retain memory of their initial conditions rather than converging to a unique slow-roll curve, as illustrated in Fig.~1. Consequently, the curvature perturbation does not freeze out, but instead grows exponentially as $\mathcal{R} \propto a^{\beta}$ on superhorizon scales.

\begin{figure}
    \centering
    \includegraphics[width=0.7\linewidth]{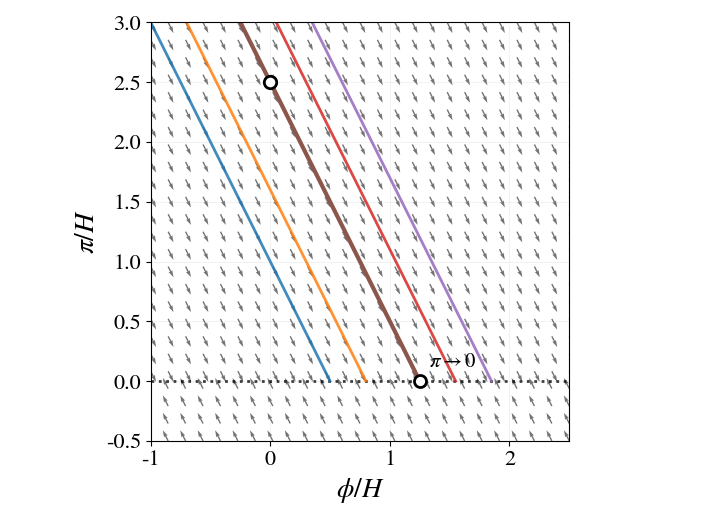}
    \caption{Phase-space portrait of non-attractor constant-roll inflation in the ($\phi/H$,$\pi/H$) plane. Arrows indicate the physical-time flow, and the solid curves show the analytical non-attractor trajectories $\pi=\pi_*-\beta(\phi-\phi_*)$. Here $p=1.25$, giving $\beta=2$. The trajectories approach the $\pi=0$ line at different values of $\phi$, illustrating the memory of the initial conditions characteristic of the non-attractor phase.}
    \label{fig:placeholder}
\end{figure}
%%

%%%%%%%%%%%%%%
\subsection{Logarithmic non-Gaussianity}
%%%%%%%%%%%%%%

According to the $\delta N$ formalism, the curvature perturbation $\mathcal{R}$ is identified with the perturbation in the $e$-folding number measured between an initial flat slice and a final uniform $\phi$ slice. Considering perturbations evaluated at $N$ and $N_*$, we obtain
\begin{align}
\delta N &= \frac{2p-1}{3}\ln\left(\frac{\pi+\delta\pi}{\pi}\right)\,, \\
\delta N_* &= \frac{2p-1}{3}\ln\left(\frac{\pi_*+\delta\pi_*}{\pi_*}\right)\,.
\end{align}

The total curvature perturbation is therefore
\begin{equation}\label{Rexp}
\mathcal{R} = \delta(N-N_*) = \delta N - \delta N_*
= \frac{2p-1}{3}\left[\ln\left(1+\frac{\delta\pi}{\pi}\right)
- \ln\left(1+\frac{\delta\pi_*}{\pi_*}\right)\right]\,.
\end{equation}

Note that from the solution~\eqref{phiNsol}, \eqref{piNsol} and \eqref{Csol}, we can also derive the equality:
\begin{equation}
\pi + \frac{3}{2p-1} \phi = \pi_* + \frac{3}{2p-1} \phi_*~\,.
\end{equation}

Since at the initial time $\delta \pi$ can be negligible~\cite{Namjoo:2012aa, Pi:2022ysn} and at $N=N_*$ (final time) comoving slice is taken ($\delta \phi_* = 0$), this equality gives
\begin{equation}\label{deltapiphi}
\delta \pi_* {\approx}\frac{3}{2p-1} \delta \phi~\,.    
\end{equation}

Consequently, {inserting~\eqref{deltapiphi} into~\eqref{Rexp},} the curvature perturbation is 
\begin{equation}\label{Rphi}
\mathcal{R} \approx 
-\frac{2p-1}{3}\ln\left(1+\frac{3}{2p-1}\frac{\delta\phi}{\pi_*}\right)\,.
\end{equation}

Assuming that the relative perturbation $\delta\phi/\pi_*$ obeys the Gaussian distribution, according to~\eqref{Rphi}, one may define the corresponding linear curvature perturbation $\mathcal{R}_G$ as
\begin{equation}\label{RRG}
\mathcal{R}
= -\frac{2p-1}{3}\ln\left(1-\frac{3}{2p-1}\mathcal{R}_G\right)\,,
\qquad
\mathcal{R}_G = -\frac{\delta\phi}{\pi_*}\,.
\end{equation}
%

%%%%%%%
\subsection{Probability Density Function (PDF)}
%%%%%%%

Since $\mathcal{R}$ is related to the Gaussian variable $\mathcal{R}_G$ through the nonlinear mapping~\eqref{RRG}, its probability distribution deviates from Gaussianity. Using the transformation rule
\begin{equation}
    P(\mathcal{R}) = P_G(\mathcal{R}_G)\left|\frac{\dd \mathcal{R}_G}{\dd \mathcal{R}}\right|\,,
\end{equation}
we obtain
\begin{align}\label{Pform}
P(\mathcal{R})
&= \left|\frac{\dd}{\dd \mathcal{R}}
\left[\frac{1-e^{-\frac{3}{2p-1}\mathcal{R}}}{3/(2p-1)}\right]\right|
\frac{1}{\sqrt{2\pi\sigma^2}}
\exp\left[-\frac{\mathcal{R}_G(\mathcal{R})^2}{2\sigma^2}\right]\nonumber \\
&=\frac{1}{\sqrt{2\pi\sigma^2}}
\exp\left[
-\frac{1}{2\beta^2\sigma^2}
\left(e^{-\beta\mathcal{R}}-1\right)^2
-\beta\mathcal{R}
\right]\,,
\end{align}
where we have used $\beta = 3/(2p-1)$ in the last step, and $\sigma^2$ denotes the variance of $\mathcal{R}_G$. 

In order to demonstrate the tail of the distribution above, we consider the case where $\beta\mathcal{R}\gg 1$, then we obtain
\begin{equation}\label{Pasymptotic}
P(\mathcal{R}) \rightarrow \frac{1}{\sqrt{2\pi\sigma^2}}\exp\left(-\beta \mathcal{R}\right)\,.
\end{equation}

Comparing~\eqref{Pasymptotic} with the case of the Gaussian distribution, it is evident that~\eqref{Pasymptotic} gives an enhanced tail of the exponential tail. Therefore, \eqref{Pform} implies an enhanced probability for the generation of large fluctuations, which could lead to the formation of primordial black holes.

%%%%%%%%%%%%%%%
\subsection{Violation of Maldacena's consistency relation}
%%%%%%%%%%%%%%%

The non-attractor nature of the constant-roll phase has profound implications for standard cosmological consistency relations. In conventional single-field attractor slow-roll inflation, the curvature perturbation remains constant outside the horizon, and time-translation invariance leads to Maldacena's consistency relation~\cite{Maldacena:2002vr}. This theorem gives a relation between the squeezed-limit bispectrum parameter and the spectral tilt as $f_{\text{NL}} = 5(1-n_s)/12$, which vanishes for a scale-invariant spectrum.

To extract the local non-Gaussianity parameter $f_{\text{NL}}$ predicted by our analytical logarithmic mapping, from~\eqref{RRG}, we perform a Taylor expansion of the physical curvature perturbation $\mathcal{R}$ around the linear Gaussian field $\mathcal{R}_G$:
\begin{equation}
    \mathcal{R} = \mathcal{R}_G + \frac{1}{2} \cdot \frac{3}{2p-1} \mathcal{R}_G^2 + \dots \equiv \mathcal{R}_G + \frac{3}{5}f_{\text{NL}} \mathcal{R}_G^2 + \cdots\,.
\end{equation}

Comparing the coefficients at the second order directly yields the local-type non-Gaussian amplitude, we obtain:
\begin{equation}\label{fnlbeta}
    f_{\text{NL}} = \frac{5}{2(2p-1)} = \frac{5}{6}\beta \,.
\end{equation}

On the other hand, as derived for this background in~\cite{Hirano:2016gmv}, the spectral tilt is given by
\begin{equation}\label{nsbeta}
n_s - 1 = 3 - \beta~\,.
\end{equation}

Therefore, combining~\eqref{fnlbeta} and~\eqref{nsbeta}, the relation between $f_{\rm NL}$ and the spectral tilt in the non-attractor CR phase is given by
\begin{equation}
    f_{\rm NL} = \frac{5}{2} - \frac{5}{6}(n_s - 1) \,.
\end{equation}

This result indicates the violation of Maldacena's consistency relation due to the non-attractor behavior, which is already known in the case of USR.

\section{Discussion and conclusion}

In this paper, we systematically investigated primordial non-Gaussianity in non-attractor CR inflation 
in the presence of non-canonical kinetic terms of the inflaton field. A defining feature of this framework is its non-attractor nature. By incorporating a general power-law kinetic function $F \propto X^{p-1}$, we showed that the background evolution is governed by the CR parameter $\beta = 3/(2p-1)$, with the second slow-roll parameter fixed at $\eta = -(\beta+3)$. Unlike standard slow-roll inflation, where the field velocity rapidly decays to a unique trajectory, this non-attractor phase retains a strong dynamical memory, causing the scalar field kinetic energy to evolve actively.

These background dynamics directly drive the unique super-horizon evolution of curvature perturbations. While traditional spatial perturbations freeze out immediately after horizon exit, our non-attractor phase forces the field velocity to decay exponentially as $\pi \propto a^{-\beta}$, converting the standard decaying mode of $\mathcal{R}$ into a super-horizon growing one ($\mathcal{R} \propto a^{\beta}$). Utilizing the $\delta N$ formalism, we demonstrated that this growth maps Gaussian quantum fluctuations into a physical curvature perturbation via an analytical logarithmic relation. Crucially, this mechanism reshapes the probability distribution, generating a heavy exponential tail $P(\mathcal{R}) \propto \exp(-\beta \mathcal{R})$. Such tails are an intrinsic signature of the model, which may affect primordial black hole formation~(see, e.g., \cite{Inui:2024fgk}).

Furthermore, this continuous super-horizon evolution physically explains the violation of Maldacena's consistency relation.  
In our framework, the continued super-horizon evolution of the non-attractor mode invalidates the usual attractor assumption underlying the standard
consistency relation, generating a local non-Gaussianity $f_{\text{NL}} = 5\beta/6$. For physical kinetic indices $p \ge 1$, this amplitude is strictly upper-bounded by $f_{\text{NL}} \le 2.5$. By connecting this parameter to the spectral tilt via $n_s - 1 = 3-\beta$, we established a direct observational relation between $f_{\rm NL}$ and $n_s$ within the non-attractor regime considered here. This proves that non-attractor inflation evades slow-roll suppression while naturally capping local-type non-Gaussianity at $\mathcal{O}(1)$.

Our results highlight several important directions for future work. Since a realistic universe must eventually transition back to a slow-roll attractor, analyzing the matching conditions across this boundary is essential to track the final freeze-out of the exponential tail. Additionally, evaluating one-loop stability and perturbative unitarity bounds will provide a crucial theoretical check on these models. Finally, confronting the secondary scalar-induced gravitational wave spectra with pulsar timing array data and future observatories will offer a direct probe of these early-universe kinetic dynamics.

\begin{acknowledgments}
We thank the workshop at Yukawa Institute for Theoretical Physics (YITP-T-26-05) for the fruitful discussion.
This work was supported in part by the Japan Society for the Promotion of Science (JSPS) KAKENHI Grant Numbers  JP23H00108 and JP24K00627~(SY). This work was also
supported in part by the Fundamental Research Funds for the Central Universities, and by the National Natural Science Foundation of China (NSFC) Grants Nos. 12475060 and W2611007, Project 24ZR1472400 sponsored by Natural Science Foundation of Shanghai, and Shanghai Pujiang Program 24PJA134~(YZ). 

\end{acknowledgments}

\bibliographystyle{unsrt}
\bibliography{ref_SY}

\end{document}